\documentclass[a4paper,12pt]{article}

\usepackage[english]{babel}

\usepackage[letterpaper,top=2cm,bottom=2cm,left=3cm,right=3cm,marginparwidth=1.75cm]{geometry}

\usepackage{amsmath}
\usepackage{graphicx}
\usepackage[colorlinks=true, allcolors=blue]{hyperref}
\usepackage{booktabs}
\usepackage{threeparttable}
\usepackage{adjustbox}
\usepackage{graphicx}
\usepackage{caption}
\usepackage{geometry}
\usepackage[title]{appendix}
\usepackage{authblk}
\usepackage{hyperref}
\usepackage{float}
\usepackage{graphicx}  
\usepackage{subcaption}  
\usepackage{adjustbox}
\usepackage{graphicx}
\usepackage{caption}
\usepackage{geometry}
\usepackage[title]{appendix}
\usepackage{authblk}
\usepackage{hyperref}
\usepackage{float}
\usepackage{longtable}
\usepackage{authblk}

\usepackage[style=authoryear,backend=biber]{biblatex}
\title{The Impact of Digitization Policies on Blood and Plasma Donations and
Donor Retention}
\author[1]{Lorenzo Santini}
\author[1]{Sibilla Di Guida}
\author[2]{Dario Menicagli}
\author[1]{Francesco Serti}
\affil[1]{AXES - IMT School for Advanced Studies Lucca}
\affil[2]{University of Florence}

\begin{document}
\maketitle

\begin{abstract}
Maintaining a stable blood supply is a central challenge for healthcare systems, particularly in countries where blood donation relies on voluntary and non-remunerated contributions. This paper evaluates the effectiveness of two low-cost digital communication services introduced by AVIS Toscana, a regional branch of Italy’s largest blood donation organization: a Reminder Service, which sends e-mail reminders before scheduled donation appointments, and a Thank-You-Message Service, which sends follow-up e-mails after donation. Using administrative data covering 913,392 donations across 154 local branches between 2012 and 2019, we exploit the staggered adoption of these services to estimate their impact on donation volumes through a Difference-in-Differences approach. We complement this analysis with individual-level fixed-effects regressions on a sample of 35,662 first-time donors to examine donor retention. Our main estimates indicate that digital communication policies increase whole blood donations by approximately 7.6\%, with larger relative effects among female and younger donors, while no comparable effects emerge for plasma donations. At the individual level, exposure to thank-you messages is associated with a 3.2 percentage point increase in the probability of returning within one year and a shorter time between the first and second donation. Evidence of a persistent increase in return rates over a two-year horizon is limited, while stronger associations emerge in smaller local branches. These findings highlight the potential of simple, low-cost and scalable digital communication strategies to improve donor engagement and inform more targeted policies for the sustainability of voluntary blood donation systems.
\end{abstract}

\vspace{1.5 cm}



\medskip


\medskip

\noindent\textbf{CRediT authorship contribution statement}

\noindent\textbf{Lorenzo Santini:} Conceptualization, Methodology, 
Validation, Data curation, Formal analysis, Writing -- original draft, 
Visualization.

\noindent\textbf{Sibilla Di Guida:} Supervision.

\noindent\textbf{Dario Menicagli:} Resources.

\noindent\textbf{Francesco Serti:} Supervision, Conceptualization, 
Writing -- review \& editing.

\medskip

\noindent\textbf{Declaration of interests:} The authors declare no competing interests.

\medskip

\noindent This research was supported by the “Resilienza Economica e Digitale” project (CUP D67G23000060001) funded by the Italian Ministry of University and Research (MUR) as “Department of Excellence” (Dipartimenti di Eccellenza 2023-2027, Ministerial Decree no. 230/2022)

\setcounter{page}{0}
\thispagestyle{empty}

\pagebreak \newpage

\section{Introduction}

Ensuring a stable and sufficient blood supply is a critical public health priority, especially in countries where blood donation is based primarily on voluntary contributions. Italy, like many European countries \autocite{graf2023blood}, operates a voluntary, non-remunerated blood donation system \autocite{guiddi2015new}, where donor recruitment and retention are largely managed by non-profit associations rather than by hospitals directly \autocite{bani2011motivation}. Among these organizations, AVIS (Associazione Volontari Italiani del Sangue) is the largest and most influential one. Founded in 1927, AVIS operates through a national network of local units, or \textit{sezioni}, which work at regional and community level to raise public awareness, recruit new donors, and retain existing ones \autocite{saturni2017vis}.

Maintaining an adequate blood supply has become increasingly challenging due to demographic change, seasonal shortages, and crisis events, all of which threaten the sustainability of blood reserves. One of the most relevant structural challenges is population aging, which is expected to widen the gap between blood supply and demand in most developed countries \autocite{seifried2011much}. Older populations require more transfusions and more complex surgical procedures \autocite{greinacher2010demographic}, while younger age groups, who represent the primary donor base, are shrinking \autocite{greinacher2010demographic}. These trends make donor retention and the stabilization of donation frequency central policy objectives for healthcare systems.

In this context, digital communication tools offer potentially cost-effective strategies to improve donor management and strengthen the relationship between donation organizations and volunteers. \autocite{niklas2023impact} Automated reminders may help lowering organizational frictions by reducing missed appointments and facilitating repeated donations. At the same time, follow-up thank-you messages may reinforce trust, recognition, and donors' perceived social contribution, improving long-term engagement and the probability of returning after a first donation. Because these interventions are low-cost, scalable, and easily implementable, they represent particularly attractive policy tools for healthcare organizations operating under resource constraints \autocite{bilancini2021symbolic,carter2011donor}.

Existing literature has shown that digital interventions can affect blood donor behavior through several channels, including SMS reminders, symbolic recognition, social media campaigns, and digital donor communities \autocite{ou2020effective,fosgaard2020can,bilancini2022prosocial,torrent2021using}. However, most of this evidence relies on randomized interventions, short-term communication campaigns, or highly specific institutional settings. Much less is known about the effectiveness of routine digital communication policies implemented at scale by blood donation organizations in real-world environments. In particular, evidence remains limited on whether these low-cost digital tools can simultaneously improve both donor recruitment and donor retention in voluntary, non-remunerated donation systems.

This paper addresses this gap by studying the impact of two digital communication services introduced by AVIS Toscana, one of the biggest regional branches of Italy's largest blood donation organization. Using detailed administrative data covering 913,392 donations across 154 local AVIS branches between 2012 and 2019, we evaluate two e-mail-based policies. The first is the \textit{Reminder Service} (\textit{Servizio Promemoria}), which sends donors an e-mail reminder before their scheduled donation appointment, including date, time, and location, with the aim of reducing no-shows and increasing participation. The second is the \textit{Thank-You-Message Service} (\textit{Servizio Ringraziamento}), which sends donors a personalized follow-up message after donation to express gratitude and reinforce the social value of their contribution.

To evaluate the impact of these services on donation volumes, we exploit their staggered adoption across local branches between 2015 and 2019 and apply the Difference-in-Differences approach developed by \textcite{callaway2021difference}, using an administrative panel dataset aggregated at the local section-year level. Building on the same staggered adoption setting, we then complement this analysis by examining first-time donor retention through cohort-based individual-level regressions with donor-level controls and branch and year fixed effects. This second analysis draws on a cross-section of 35,662 first-time donors and focuses on both the probability of returning for a second donation and the time elapsed between the first and second donation.

Our results show that digital communication policies significantly increase whole blood donations, while no comparable effects emerge for plasma donations. In branch-level analysis, the effects on donation volumes emerge, moreover, to be stronger among female and younger donors, suggesting substantial heterogeneity in responsiveness to digital interventions. At the individual level, the Thank-You-Message Service is associated with a higher probability of returning within one year and a shorter time between the first and second donation, particularly for whole blood donors, suggesting that follow-up communication may encourage first-time donors to return sooner. Some heterogeneity also emerges across local AVIS branches, with stronger associations observed in smaller branches, while differences by gender and age are less consistent.

Our work contributes to the health economics literature on donor retention and healthcare resource management in three main ways. Firstly, it provides large-scale administrative evidence on the effectiveness of digital donor management policies in a real-world institutional setting. Moreover, the paper jointly evaluates both extensive-margin outcomes (the probability of returning) and intensive-margin outcomes (the frequency and timing of donations), offering a more complete perspective on donor engagement. Furthermore, by distinguishing between blood and plasma donations and exploring heterogeneity by gender, age, and branch size, it provides evidence that can inform more targeted and cost-effective policy design for blood donation organizations.

The findings highlight how relatively simple and inexpensive digital communication strategies can improve the sustainability of voluntary blood donation systems and help healthcare organizations also to address one of the most persistent challenges in blood supply management: turning first-time donors into regular contributors.

The remainder of the paper is organized as follows. Section \ref{sec:literature} reviews the related literature on digital communication strategies in the context of blood donation and donor retention. Section \ref{sec:datasample} describes the data sources and sample construction. Section \ref{sec:ana} presents the empirical framework, including the definition of outcomes, treatments, and identification strategies for both donation volumes and donor retention. Section \ref{sec:res} reports the main empirical results on the impact of digitization policies on blood and plasma donations, as well as on first-time donor retention. Finally, Section \ref{sec:disc} discusses the interpretation of the findings and their policy implications.

\section{Literature}
\label{sec:literature}

Maintaining a stable donor base is one of the central challenges for the sustainability of voluntary blood donation systems and, more broadly, for healthcare resource management. In voluntary unpaid donation systems, ensuring an adequate blood supply depends not only on recruiting new donors, but especially on retaining existing ones and transforming first-time donors into regular contributors \autocite{titmuss1970gift, van2015easy, bednall2013systematic}. From a health economics perspective, blood donation represents a particularly relevant setting in which prosocial behavior, institutional design, and supply constraints interact: blood donation indeed represents a “priceless market” in which standard price mechanisms are largely absent and blood supply depends on repeated voluntary contributions and on the efficiency in reducing frictions in donor management \autocite{sun2016solving}. Previous studies have shown that donor behavior is shaped not only by altruistic motivations, but also by the quality of the relationship between donors and collection centers \autocite{wildman2009blood,schreiber2006convenience}. This makes donor retention policies particularly important for the long-term stability of blood supply systems.

A first strand of literature focuses on direct communication strategies such as reminders and thank-you messages, which are the interventions most closely related to the policies studied in this paper. Reminder messages can reduce transaction costs and missed appointments by helping donors remember scheduled donations and by lowering organizational frictions associated with participation. In a randomized field experiment in Guangzhou, \textcite{ou2020effective} show that altruistically framed SMS reminders significantly improve donor reactivation rates, particularly among previously inactive donors. Similarly, \textcite{sun2019mobile} find that reminders can increase individual donation activity, although their effectiveness is more limited when the objective involves coordinating offline group donations rather than individual participation.

Thank-you messages and symbolic recognition represent another important mechanism for improving donor retention. By reinforcing the perceived social value of donation and strengthening the relationship between donors and donation centers, these interventions may increase repeat donations and shorten the time between donations. \textcite{fosgaard2020can}, using a large Australian sample, show that thank-you messages increase subsequent donations particularly among frequent donors and plasma donors, with effects varying according to the timing of the message. More generally, symbolic incentives and recognition mechanisms have been shown to affect donation frequency and donor persistence over time \autocite{bilancini2021symbolic,carter2011donor}. These findings suggest that relatively simple and low-cost communication tools may generate meaningful improvements in donor retention. This is also consistent with broader evidence showing that low-cost non-monetary interventions can be particularly effective when targeted at donor retention rather than initial recruitment \textcite{leipnitz2018providing}.

A broader literature examines the role of digital platforms and social media in promoting donor engagement. Digital communities may strengthen trust, social influence, and donors’ identification with the donation process, thereby increasing both willingness to donate and actual donation behavior. \textcite{torrent2021using} show that participation in digital donor communities significantly predicts both donation intentions and realized donations in Latin America and Spain. Similarly, \textcite{mcelfresh2020matching} analyze Facebook’s blood donation tool and find that targeted notifications increase participation by connecting users to local donation opportunities. In lower-resource settings, even simpler digital tools may be effective: \textcite{appiah2018determinants} provide evidence from Ghana showing that mobile phone caller tunes designed to promote blood donation improve awareness and attitudes toward donation. Together, these studies suggest that digital communication can improve donor engagement through multiple channels beyond standard appointment reminders.

A related literature in health economics studies the role of monetary and non-monetary incentives in blood donation systems. Since the seminal contribution of \textcite{titmuss1970gift}, the debate has focused on whether direct financial rewards may crowd out intrinsic motivation and undermine voluntary donation systems. More recent work shows that both monetary and symbolic incentives can affect donor behavior, although their effectiveness depends strongly on institutional context and donor characteristics \autocite{lacetera2012will,lacetera2010all,lacetera2013economic}. \textcite{graf2023blood} document substantial international heterogeneity in donor incentives across 63 countries, highlighting that many systems continue to rely primarily on non-financial rewards and symbolic recognition. In voluntary unpaid donation systems such as the Italian one, low-cost digital communication policies may therefore represent a particularly attractive alternative to direct financial incentives, allowing organizations to strengthen donor retention without altering the non-remunerated nature of donation.

However, most of the existing evidence relies on randomized interventions, short-term communication campaigns, or highly specific institutional contexts. Much less is known about the effectiveness of routine digital communication policies implemented at scale by blood donation organizations operating in real-world settings. In particular, limited evidence exists on whether these interventions can jointly improve both donor recruitment and donor retention in voluntary, non-remunerated donation systems. Existing studies also rarely distinguish between different types of donations, such as whole blood and plasma donations, despite their substantial differences in donor commitment and organizational management.

This paper contributes to this literature by providing large-scale administrative evidence on the causal effects of digital communication policies implemented by AVIS Toscana, the regional branch of Italy’s largest blood donation organization. Unlike most previous studies, we jointly evaluate both branch-level effects on donation volumes and individual-level effects on first-time donor retention, combining extensive-margin and intensive-margin outcomes. Moreover, by distinguishing between blood and plasma donations and exploring heterogeneity by gender, age, and local branch size, we provide evidence on which donor groups respond most strongly to digital interventions and on how healthcare organizations can design more targeted and cost-effective donor retention policies.

\section{Data and Sample}
\label{sec:datasample}

Through a partnership with AVIS Toscana, the regional division of AVIS, the biggest voluntary blood donation organization in Italy, this study makes use of a special administrative dataset. The raw data comprises detailed records of all whole blood and blood component donations made in Tuscany in AVIS local branches between 2012 and 2019, totaling 913,392 donations across 154 local sections. Each observation represents a single donation event and offers detailed information at both donor and donation levels. For instance, our available information ranges from donor demographics (donor's age, gender, and blood type) to donation details (donation center, date, and type of donation - whole blood or plasma).

This donation-level dataset is integrated with policy implementation data indicating whether each local branch activated either or both digital communication services, and if so, the precise date of policy activation, in order to examine the effects of the two digitization policies implemented by different AVIS branches. Further context regarding the organizational traits and donor engagement strategies of each branch was provided by the integration of this dataset with comprehensive administrative data from AVIS ("Scheda A") at the local section level.

Two analytical samples have then been created from this extensive dataset to support the different empirical analyses performed:

(1) A Panel Dataset at Local Branch Level: Individual donation observations for each AVIS local branch are aggregated annually to create a panel dataset, which is used to assess the policy impact at the branch level. Data on annual total donations, donor demographics by branch, and policy adoption status are all included in this panel dataset. With the help of this structure, we can apply reliable causal inference techniques to calculate the effects of digitization policies on the number of donations overall at the branch level.

(2) A Cross-Sectional Dataset at Donor Level, in which each observation corresponds to a distinct first-time donor. The sample includes 41,802 individuals whose first donation occurred between 2012 and 2019. For the retention analysis, we subsequently restricted the sample to donors whose first donation occurred between 2012 and 2018, ensuring a common potential follow-up period of at least two years for all individuals. The resulting analytical sample comprises 35,662 first-time donors. Although structured as a cross-section with one observation per donor, the dataset incorporates temporal information from each individual's donation history, including the timing of the first donation and whether and when a subsequent donation occurred, as well as information on the activation of the digital services at the donor's local AVIS branch. The observation period extends through 2020 for this part of the analysis, allowing donations recorded after the initial donation to be used as follow-up information for donors entering the analytical sample between 2012 and 2018. Using these data, we examine whether first-time donors return for a second donation and, when they do, the time elapsed between the first and second donation.

Combining these two analytical datasets allows for an assessment of digital communication policies at both the organizational (local branch) and individual donor levels, considering their effects on overall donation activity as well as on the subsequent retention of first-time donors.

\section{Analysis: Outcomes, Treatments and Methods}\label{sec:ana}

Our empirical analysis is organized in two separate but complementary dimensions in order to provide a complete and multifaceted evaluation of the effectiveness of the digitization policies put in place by AVIS Toscana. As a consequence of that, we first evaluate how the automated Reminder and Thank-You-Message services affect overall donor engagement at the local branch level. Second, we look at how well the Thank-You-Message policy works to keep new donors coming back, i.e., the donor retention. Thanks to such a dual analytical approach, we can differentiate between the more focused, individual-level effects on maintaining donor commitment over time (retention) and the broader effects on overall donor behavior. By taking into account both these aspects, we expect to gain insights into how digital communication strategies affect both the short-term response to donations and the long-term viability of donor involvement.

Therefore, Section \ref{sec:anaNdon} presents the evaluation of digitization policies on the overall number of donations at the local branch level, while Section \ref{sec:anaRet} focuses specifically on their effects on the retention among first-time donors at the individual level.

\subsection{Digital Services Impact on Number of Donations}\label{sec:anaNdon}

\subsubsection{Outcome Variables}

The main outcome focused in this first part of the analysis is represented by the absolute number of donations, i.e., the total yearly blood donation activity at the level of AVIS local branches in Tuscany. Such a variable allows us to capture a metric of the general donor engagement and can be seen as a primary indicator to assess the overall efficacy of our digital communication policies of interest.

Furthermore, the analysis is refined through the investigation of multiple sources of possible heterogeneity in policy effects.
The first is heterogeneity per type of donation, which consists of assessing as outcomes the number of whole blood and plasma donations independently. In light of the fundamentally different features and incentives connected to these two donation types, this distinction can be particularly informative. Indeed, donations of whole blood, which represent about 60.4\% of all the donations recorded in our dataset, usually only take 10 to 15 minutes to complete. They are the most popular and well-known type of blood donation, likely involving less reflection or planning by donors. On the other hand, a plasma donation is much longer, taking between 40 and 50 minutes per session, and it is likely to reflect a more thoughtful choice and a more steadfast commitment from the donor. Plasma donors can even tend to develop closer relationships with staff members at local AVIS branches, which reflects a more consistent donation pattern. Thus, by examining these two categories independently, we can expect different results in the impact of our digital policies, as a reflection of the different social dynamics and motivations that are in place.

We also investigate whether the effectiveness of digital policies varies by donors' demographic characteristics, particularly gender and age. For this purpose, we take into account the number of donations made by men and women separately, in order to evaluate gender-based disparities in responsiveness to the interventions. In terms of age heterogeneity, we use 35 years as the cutoff point to separate younger and older donors, which is in line with the classification that AVIS uses to target some of its specific promotional initiatives and events. In particular, in the data AVIS collects, people under 35 are typically categorized as “young donors” and those over 35 as “older donors,” adjusting their recruitment and retention strategies accordingly. Therefore, in order to determine age-related differences in responsiveness to digital communication policies, we separately analyze the number of donations made by young donors (under 35) and older donors (over 35).

Additionally, our analysis takes into account specific subgroups that are determined by combining these three dimensions. We specifically assess the effects of the policies on subcategories, including young male donors, young female donors, older male donors, older female donors, young blood donors, older blood donors, and so on. Thanks to this detailed subgroup analysis, we can be informed about which donor segments are most responsive to digital interventions, also with the aim of gaining more insightful suggestions for future policy refinements and potential further interventions.

\subsubsection{Treatment}

As we mentioned in the previous sections, our empirical analysis takes into account as treatments two separate digital interventions: the Reminder Service and Thank-You-Message Service, implemented at the AVIS local section level. However, we performed a correlation analysis on the activation of such services and the result, pictured in Table \ref{tab:corr}, indicates that the launch of these two services shows a strong correlation (0.6916). This significant correlation suggests that local AVIS branches have a propensity to deploy both services simultaneously or quickly after one another. In particular, when a branch launches the Reminder or the Thank-You-Message Service, it frequently activates the other service shortly after, indicating a complementary approach in their adoption strategies.

Therefore, for this part of the analysis, we combine the two treatments into a single general treatment measure called "Service Activation". That is, once a local branch activates at least one of these two digital services, it is marked as treated. Each branch's precise treatment timing reflects the year when the first among the Reminder or Thank-You-Message service was made available. We can precisely define each branch's treatment status with this aggregated measure, which guarantees a reliable assessment of the overall effect of digital interventions on a general donation engagement outcome such as the number of donations.

\begin{table}[htbp]
\centering
\begin{adjustbox}{width=\textwidth}
\begin{tabular}{lcc}
\toprule
             & \text{Reminder act.} & \text{Thank-You-Message act.} \\
\midrule
\text{Reminder act.} & 1.0000 &        \\
\text{Thank-You-Message act.} & 0.6916 & 1.0000 \\
\bottomrule
\end{tabular}
\end{adjustbox}
\caption{Correlation between activation of Reminder Service and Thank-You-Message Service.}
\label{tab:corr}
\end{table}

\subsubsection{Methodology and Identification Strategy}

In this part of the analysis, we use a staggered Difference-in-Differences (DiD) approach to estimate the causal impact of digital communication policies on the number of donations at the section level. Since local AVIS branches have adopted these policies in gradual and heterogeneous time moments, our main analytical framework follows the methodology developed by \cite{callaway2021difference}. Indeed, our empirical context, where various branches activated the digital policies in different years between 2015 and 2019, is perfectly aligned with this approach's ability to handle a staggered design with multiple treatment timings.

The selected approach by Callaway and Sant’Anna addresses issues such as biases arising from heterogeneous treatment effects and staggered implementation, which can be associated with traditional two-way fixed-effect DiD methods. Moreover, it allows us to flexibly define different control groups, which we can exploit to test the robustness of our findings. Indeed, our analyses are specifically repeated with three distinct definitions of the control group: 1) branches that never applied the policy ("never treated"), 2) branches that did so later in the observation period ("yet-to-be-treated"), and 3) a combined group that included both "never treated" and "yet-to-be-treated" branches. By using these various groups, we can test the critical assumption of parallel trends explicitly and make sure that our results are not dependent on the specification of a single control group.

\subsection{Digital Services Impact on First-Time Donors
Retention}\label{sec:anaRet}

This second part of our analysis evaluates the effectiveness of the Thank-You-Message Service in sustaining the retention of first-time donors, utilizing donor-level data. While finding new donors is commonly recognized as vital, turning first-time donors into frequent ones is even more crucial to the goal of maintaining a steady and adequate supply of blood products over time \autocite{van2015easy}. One of the biggest flaws in the donor lifecycle is indeed represented by the high lapse rates following the initial donation; we expect that our low-cost digital tactics could contribute to addressing this problem.

For this part, we move from the local branch-level analysis to an individual-level analysis of 35,662 first-time donors whose initial donation occurred between 2012 and 2018. This analytical sample is drawn from the original dataset of 41,802 first-time donors entering between 2012 and 2019 and ensures a common potential follow-up period of at least two years. Donors are followed after their first donation to examine whether they return for a second donation and, when they do, how long it takes them to return.. Donors are followed after their first donation to examine whether they return for a second donation and, when they do, how long it takes them to return.

In this part of the analysis, we focus solely on the Thank-You-Message Service. Unlike the Reminder Service, the Thank-You Message is specifically intended to engage donors following their donation experience and is therefore particularly relevant for studying subsequent retention. A first-time donor is considered exposed to the service when it was already active in the donor's local AVIS branch at the time of the first donation.

More in detail, this study examines how the Thank-You-Message Service can affect two specific aspects of donor retention: (i) the probability of returning for a second donation within two years, and (ii) the time elapsed between the first and second donation among donors who return within this period.

\subsubsection{Probability of Returning after First Donation}

The first indicator of donor retention is the probability of returning for a second donation within one or two years of the initial donation. To examine this extensive margin, we construct binary outcomes indicating whether a donor makes a second donation within 365 and 730 days, respectively. Each indicator equals one if a second donation is observed within the corresponding follow-up period and zero otherwise. 

The analytical sample here comprises 35,662 first-time donors, of whom 29,157 made a second donation within two years of their initial one, while the remaining 6,505 did not.

\subsubsection{Time between First and Second Donation}

The second retention indicator considers the time elapsed between the first and second donation. Since this outcome can only be observed for donors who return, the analysis is restricted to the 29,157 individuals who made a second donation within two years of their first donation. The outcome is measured as the logarithm of the number of days between the two donations. Shorter intervals can be interpreted as an indication of more rapid re-engagement with the donation process and, from an organizational perspective, may contribute to maintaining a more regular supply of blood products.

Since this analysis is conditional on observing a second donation within the two-year period, it may be affected by selection into the group of returning donors. To address this limitation, we complement the analysis with a Cox proportional hazards model reported in the Appendix, which uses the full sample of 35,662 first-time donors and treats individuals who do not return within two years as right-censored at the end of the follow-up period.

\subsubsection{Methodology and Identification Strategy}

The donor-level analysis exploits the staggered introduction of the Thank-You-Message Service across local AVIS branches. Since each first-time donor contributes a single observation, the empirical design has a repeated cross-sectional structure, with treatment exposure determined by the activation status of the service in the donor's local branch at the time of the first donation. Our baseline specification is:

\begin{equation}
Y_{ist}
=
\beta TYM_{st}
+
\mathbf{X}_{i}'\boldsymbol{\gamma}
+
\alpha_s
+
\lambda_t
+
\varepsilon_{ist},
\label{eq:donor_baseline}
\end{equation}

where $i$ indexes first-time donors, $s$ local AVIS branches, and $t$ the year of the first donation. $TYM_{st}$ equals one if the Thank-You-Message Service was active in branch $s$ when donor $i$ made the first donation, and zero otherwise. The vector $\mathbf{X}_{i}$ includes donor age and gender, while $\alpha_s$ and $\lambda_t$ denote branch and first-donation-year fixed effects. Standard errors are clustered at the local branch level, corresponding to the level at which treatment adoption varies.

Under the identifying assumption discussed below, the coefficient $\beta$ captures the average difference in the retention outcome associated with exposure to the Thank-You Message, conditional on branch fixed effects, first-donation-year fixed effects, and observed donor characteristics. To investigate whether this effect varies systematically across donor and branch characteristics, we separately estimate the following heterogeneous specification:

\begin{equation}
\begin{aligned}
Y_{ist}
={}&
\beta TYM_{st}
+
\mathbf{X}_{i}'\boldsymbol{\gamma}
+
\delta_1 \left(TYM_{st}\times Female_i\right) \\
&+
\delta_2 \left(TYM_{st}\times Age_i\right)
+
\delta_3 \left(TYM_{st}\times BranchSize_s\right) \\
&+
\alpha_s
+
\lambda_t
+
\varepsilon_{ist}.
\end{aligned}
\label{eq:donor_heterogeneity}
\end{equation}

The interaction terms capture heterogeneity in the treatment effect by gender, age, and local branch size. The main effect of branch size is absorbed by the branch fixed effects, since branch size does not vary over time in the donor-level specification. Importantly, the coefficient on $TYM_{st}$ in Equation~\ref{eq:donor_heterogeneity} is conditional on the reference values of the interacted covariates and is therefore not interpreted as the overall treatment effect. The latter is obtained from the parsimonious specification in Equation~\ref{eq:donor_baseline}, while Equation~\ref{eq:donor_heterogeneity} is used to assess treatment-effect heterogeneity.

For the extensive-margin analysis, we consider two alternative definitions of the dependent variable. $Y_{ist}$ is indeed an indicator equal to one if donor $i$ makes a second donation within one year in the first definition, and equal to one if donor  $i$ makes a second donation within two years in the second specification. Equation~\ref{eq:donor_baseline} is estimated as a linear probability model on the full analytical sample of 35,662 first-time donors with a common two-year potential follow-up period. For the analysis of return timing, $Y_{ist}$ is the logarithm of the number of days between the first and second donation, and the model is estimated on the 29,157 donors who make a second donation within two years. The return-timing specification is additionally estimated separately according to whether the second donation is a whole blood or plasma donation.

Identification derives from within-branch changes in exposure across successive cohorts of first-time donors, induced by differences in the timing of service activation across local AVIS branches. Branch fixed effects absorb time-invariant differences across branches, while first-donation-year fixed effects account for shocks common to all branches in a given year. A causal interpretation of $\beta$ therefore requires that, in the absence of the Thank-You-Message Service, retention outcomes across successive donor cohorts in branches adopting the service at different times would have evolved comparably. In particular, identification would be threatened by branch-specific time-varying factors that simultaneously affect donor retention and are correlated with the timing of service adoption. This represents a limitation of the donor-level analysis.

\section{Results}\label{sec:res}

This section is focused on reporting the results of our analysis and, in line with the previous one, is divided into two subsections specific to the two lines of examination that characterize this work.

Specifically, Section \ref{sec:resNdon} focuses on the results obtained analyzing the impact of our digitization policies on the overall number of donations, while Section \ref{sec:resRet} points out the findings of examining their effects on the retention of first-time donors.

\subsection{Digital Services Impact on Number of Donations}\label{sec:resNdon}

\begin{figure}[htbp]
\centering
\includegraphics[width=0.95\textwidth]{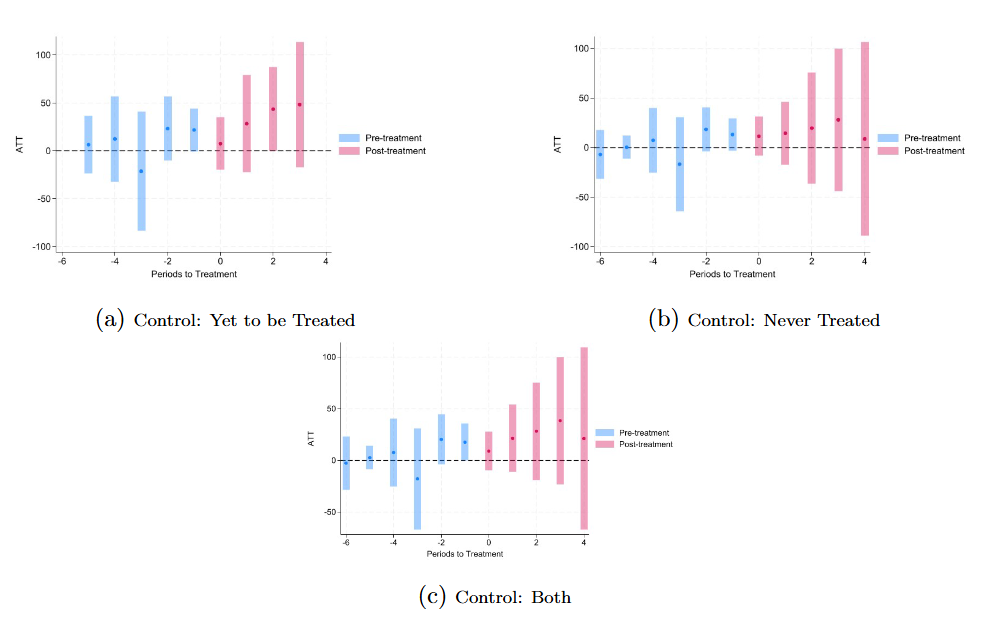}
\caption{All Donors, all types of donations}
\label{fig:alldon_alltypes}
\end{figure}

The analysis of the impact of digitization policies on blood donations initially shows limited evidence of effectiveness when considering the total number of donations across all donor types and donation categories. Specifically, the first block of Table \ref{tab:alldon_alltypes} and Figure \ref{fig:alldon_alltypes} panel (a) illustrate the Average Treatment Effect on the Treated (ATT) using the yet-to-be-treated group as the control, and show that the impact on the overall number of donations is only marginally statistically significant at the 10\% significance level (p-value = 0.099). This relatively weak statistical significance highlights that a general, aggregate measure may obscure potentially meaningful effects.

\begin{figure}[htbp]
\centering
\includegraphics[width=0.95\textwidth]{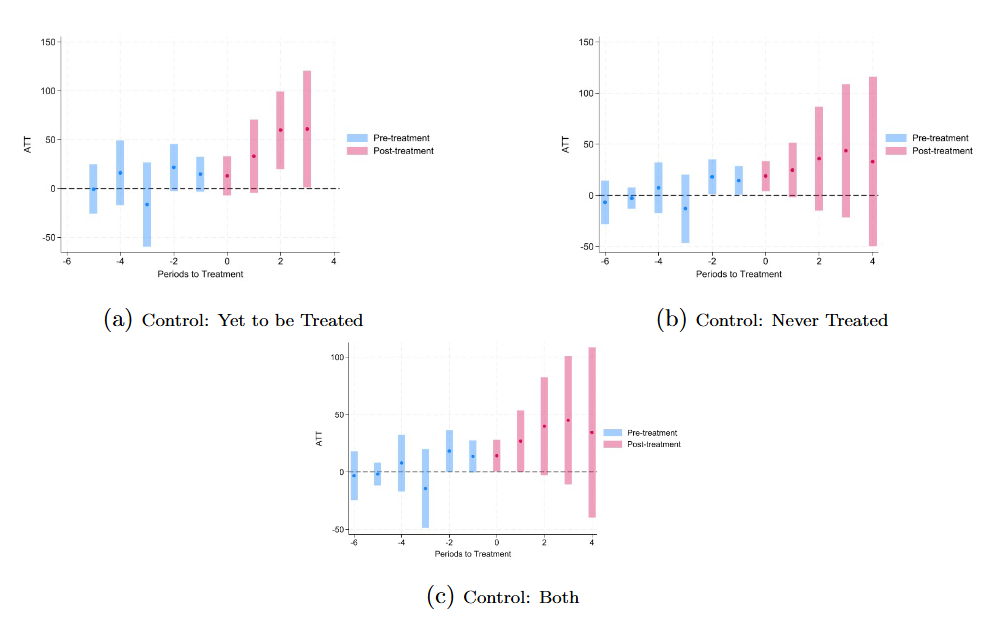}
\caption{All Donors, whole blood donations}
\label{fig:alldon_blood}
\end{figure}

However, a different and clearer pattern emerges when we analyze separately the two main types of donations, that is, whole blood and plasma donations. Focusing first on blood donations, Figure \ref{fig:alldon_blood} panel (a) and the corresponding results reported in the first block of Table \ref{tab:alldon_blood} (using the yet-to-be-treated branches as controls) reveal a clear, positive, and statistically significant effect (p-value = 0.012). Specifically, the activation of digital Services (Reminder and Thank-You messages) has led to an increase in blood donations in the treated units by approximately  7.6\%, indicating a meaningful and substantial improvement in donations.

\begin{figure}[htbp]
\centering
\includegraphics[width=0.95\textwidth]{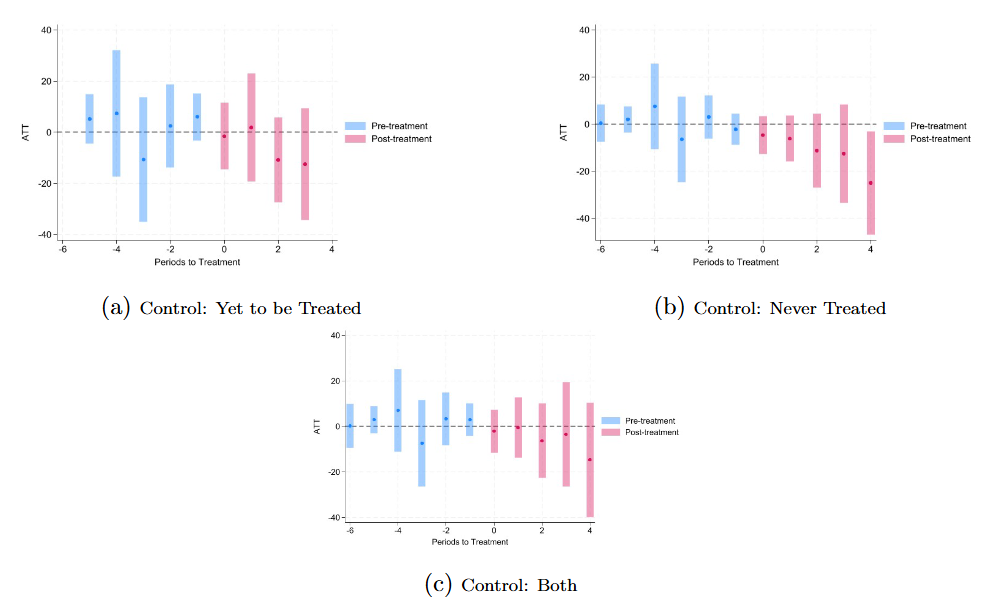}
\caption{All Donors, plasma donations}
\label{fig:alldon_plasma}
\end{figure}

Conversely, plasma donations do not exhibit the same responsiveness to the digitization policy. As indicated in Figure \ref{fig:alldon_plasma} panel (a) and the first block of Table \ref{tab:alldon_plasma}, plasma donations show no statistically significant impact of the policy (p-value = 0.401). This outcome aligns closely with our initial expectations and hypotheses, given the distinctive nature of plasma donations compared to whole blood donations. Donating plasma requires a significantly longer time commitment (40-50 minutes versus 10-15 minutes for blood) and is typically associated with regular and committed donors who often develop personal relationships with the staff of the local branch. The absence of a statistically significant effect on plasma donations is consistent with the possibility that these donors are less responsive to standardized digital communication. Their potentially stronger commitment and more established donation routines may help explain this pattern, although the available data do not allow us to directly test these mechanisms.

This differential pattern of effectiveness between whole blood and plasma donations emerges consistently across the entirety of our analysis, as will be demonstrated further when considering subgroup heterogeneities by gender and age.

\vspace{0.5em}

The analysis of gender-based heterogeneity refines our findings about how the engagement in whole blood and plasma donations is impacted by digitization policies. Separating between blood and plasma donations, Table \ref{tab:genderhet_blopla} shows distinct estimates for male and female donors. The results show that the policies only have a statistically significant and positive impact on blood donations, which is in line with the pattern observed in the overall analysis. On the other hand, no significant effect emerges for plasma donations across either gender group. Given this consistent lack of significance in the plasma outcomes, the discussion of our results focuses only on the results for blood donations.

\begin{figure}[htbp]
\centering
\includegraphics[width=0.95\textwidth]{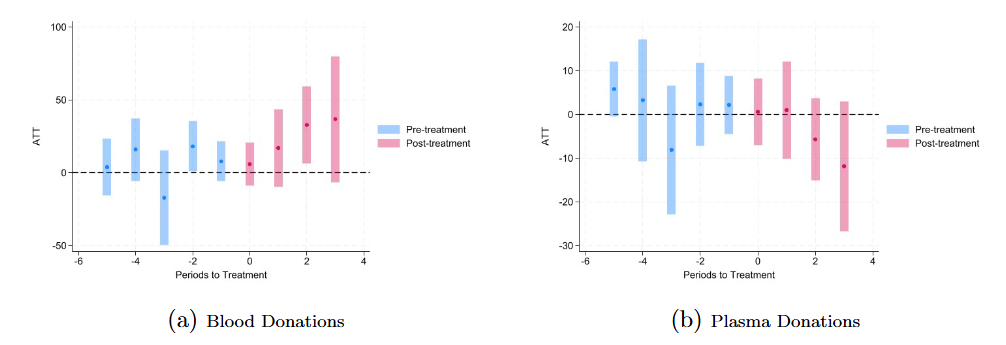}
\caption{Males' donations.}
\label{fig:males_blopla}
\end{figure}

\begin{figure}[htbp]
\centering
\includegraphics[width=0.95\textwidth]{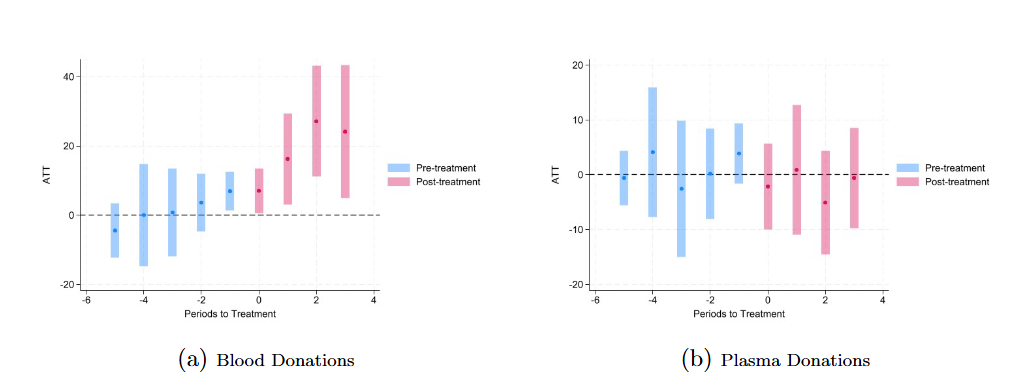}
\caption{Females' donations.}
\label{fig:fem_blopla}
\end{figure}

For male donors, as reported in Figure \ref{fig:males_blopla} and in the first two blocks of Table \ref{tab:genderhet_blopla}, the policy implementation leads to an increase in the number of blood donations, with an estimated positive effect of 5.9\%. The effect is statistically significant, indicating that activating Reminder and Thank-You messages generates a behavioral change in this subgroup. However, the effect is even more pronounced among female donors, as depicted in Figure \ref{fig:fem_blopla} and in the last two blocks of Table \ref{tab:genderhet_blopla}. In this case, the implementation of the policy corresponds to an estimated increase by about 14.22\%. This effect is also statistically significant and reflects both a larger relative increase and a stronger statistical significance level compared to the male subgroup.

Moreover, such a gender-based differential in responsiveness is not limited to the overall male and female groups. It indeed persists when examining heterogeneity by gender within age brackets, as reported in Table \ref{tab:gender_age_blood}. Among younger blood donors (under 35), male donors exhibit an approximate increase of 8.28\%, while female blood donors in the same age group show a greater increase of 13.94\%. Not only is the relative effect stronger among young women, but, also in this subgroup, it shows a stronger statistical significance.

A similar pattern is observed among older donors (over 35), still reported in Table \ref{tab:gender_age_blood}. For male blood donors in this age group, the effect corresponds to an increase by 5.14\%, while for female blood donors, the effect is again larger in relative terms, with an increase of about 14.37\%, and also here with higher significance from a statistical point of view.

\vspace{0.5em}

The last point of this part of our analysis consists in pointing out the heterogeneity by age group in the effect of our digital policies at local branch level. As we also observed above, in both the subgroups of younger (under 35) and older (over 35) donors, we find a positive and statistically significant impact of Reminder and Thank-You messages only on blood donations, while no significant effect is identified for plasma donations. In light of this instance, we focus the discussion that follows on blood donations only. 

\begin{figure}[htbp]
\centering
\includegraphics[width=0.95\textwidth]{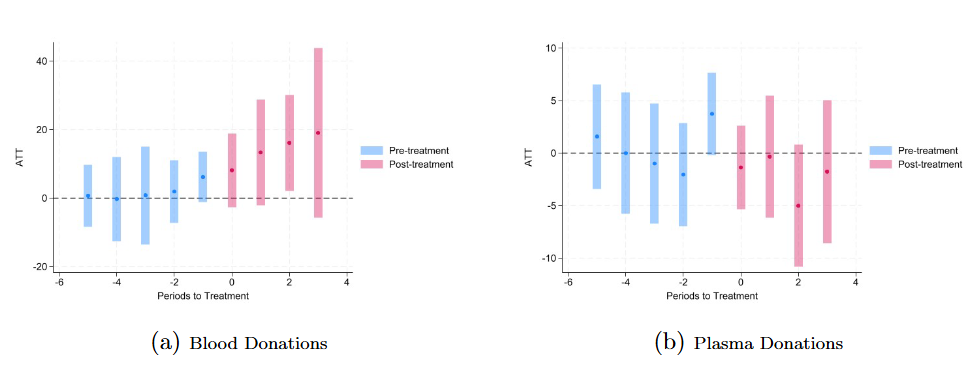}
\caption{Young donors' donations.}
\label{fig:young_blopla}
\end{figure}

\begin{figure}[htbp]
\centering
\includegraphics[width=0.95\textwidth]{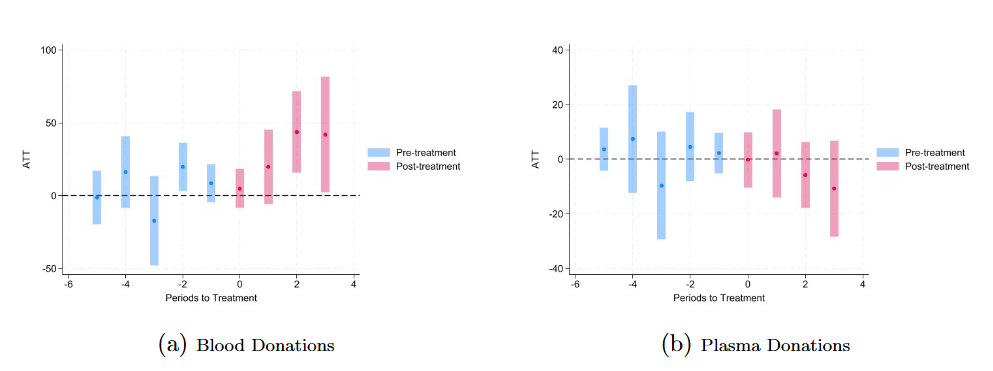}
\caption{Older donors' donations.}
\label{fig:old_blopla}
\end{figure}

We observe that the policies induce a positive and statistically significant impact both for younger and older donors, but this effect is, however, more pronounced in the subgroup of younger donors. Indeed, as illustrated in Table \ref{tab:agehet_blopla} and in Figures \ref{fig:old_blopla} and \ref{fig:young_blopla}, the number of blood donations by under-35 donors increases by, on average, 10.11\% after the policy is implemented, while for over-35 donors the increase is around 7.22\%. Hence, our estimates suggest a relatively stronger behavioral response among younger donors to the introduction of the digital policy tools, even though such a heterogeneity factor seems to be less prominent than the gender one.

\begin{figure}[htbp]
\centering
\includegraphics[width=0.95\textwidth]{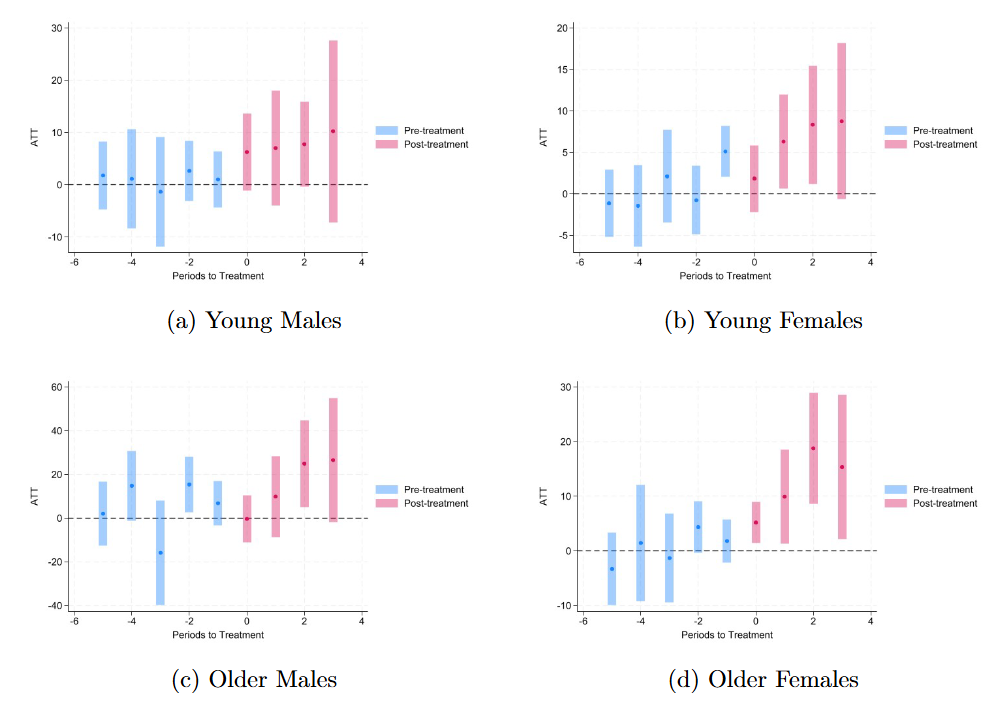}
\caption{ATT on Number of Blood Donations by Age and Gender Subgroups}
\label{fig:blood_donations_subgroups}
\end{figure}

A closer inspection of the age subgroups disaggregated by gender in Table \ref{tab:gender_age_blood} and in Figure \ref{fig:blood_donations_subgroups} confirms the general pattern while highlighting specific gender-related dynamics within each age cohort. Indeed, among male donors, the effect of the services implementation is larger for the younger subgroup: the number of blood donations among young males increases by about 8.27\%, compared to a 5.14\% increase among older males. Though slight, such a disparity aligns with the earlier findings of stronger responsiveness among younger individuals.

However, in the female donors subgroup, the differences across age appear far less pronounced. The estimated increase in blood donations among young women is indeed approximately 13.94\%, closely mirrored by the 14.37\% increase observed among older women. Both effects are statistically significant and their magnitude is very close in relative terms, suggesting that, in contrast to the male subsample, the digitization policies exert a similarly strong influence on female donors regardless of their age group.

Hence, such results highlight that, even if less pronounced than gender one, age-related heterogeneity is relevant to be considered when we assess the impact of digitization policies on donor engagement. However, this heterogeneity is marked with a clear gradient between older and younger donors among men, while the effect is more uniform across age groups when we consider donations performed by women.

\begin{table}[htbp]
        \centering
        \scriptsize
        \begin{adjustbox}{width=\textwidth}
        \begin{tabular}{lcccccc}
            \toprule
            Control Group & Coefficient & Std. Err. & z & P$>$\textbar z\textbar & [95\% Conf. Interval] & Test p-value \\
            \midrule
            \midrule
            \textbf{Yet to Be Treated} \\
            \midrule
            \text{y $=$ N° Tot. Donations} & & & & & & \\
            \text{(Mean y in Sample = 762.77)} & & & & & & \\
            \\[-0.5em]
            \text{Pre\_avg} & 8.465  & 6.207  & 1.360 & 0.173 & [-3.700, 20.630] & \\
            \text{Post\_avg} & 31.912 & 19.336 & 1.650 & 0.099 & [-5.985, 69.809] & \\
            \text{Pre-Trend Test} & & & & & & 0.1141 \\
            \midrule
            \midrule
            \textbf{Never Treated} \\
            \midrule
            \text{y $=$ N° Tot. Donations} & & & & & & \\
            \text{(Mean y in Sample = 630.39)} & & & & & & \\
            \\[-0.5em]
            \text{Pre\_avg} & 2.539  & 5.923  & 0.430 & 0.668 & [-9.070, 14.147] & \\
            \text{Post\_avg} & 16.352 & 26.401 & 0.620 & 0.536 & [-35.392, 68.097] & \\
            \text{Pre-Trend Test} & & & & & & 0.0551 \\
            \midrule
            \midrule
            \textbf{Both Yet-to-be and Never} \\
            \midrule
            \text{y $=$ N° Tot. Donations} & & & & & & \\
            \text{(Mean y in Sample = 632.96)} & & & & & & \\
            \\[-0.5em]
            \text{Pre\_avg}  & 4.516  & 4.379  & 1.030 & 0.302 & [-4.066, 13.098] & \\
            \text{Post\_avg} & 23.524 & 22.804 & 1.030 & 0.302 & [-21.172, 68.220] & \\
            \text{Pre-Trend Test} & & & & & & 0.2211 \\
            \bottomrule
        \end{tabular}
        \end{adjustbox}
        \caption{Estimates of ATT of Policy on N° Total Donations by All Donors, recap for different control groups.}
        \label{tab:alldon_alltypes}
\end{table}

\begin{table}[htbp]
        \centering
        \scriptsize 
        \begin{adjustbox}{width=\textwidth}
        \begin{tabular}{lcccccc}
            \toprule
            Control Group & Coefficient & Std. Err. & z & P$>$\textbar z\textbar & [95\% Conf. Interval]& Test p-value  \\
            \midrule
            \midrule
            \textbf{Yet to Be Treated} \\
            \midrule
            \text{y $=$ N °Blood Donations} & & & & & & \\
            \text{(Mean y in Sample = 552.84)} & & & & & & \\
            \\[-0.5em]
            \text{Pre\_avg}  & 7.122 & 5.078 & 1.400 & 0.161 & [-2.831, 17.076] & \\
            \text{Post\_avg} & 41.762 & 16.565 & 2.520 & 0.012 & [9.296, 74.228] & \\
            \text{Pre-Trend Test} & & & & & & 0.3299 \\
            \midrule
            \midrule
            \textbf{Never Treated} \\
            \midrule
            \text{y $=$ N° Blood Donations} & & & & & & \\
            \text{(Mean y in Sample = 439.94)} & & & & & & \\
            \\[-0.5em]
            \text{Pre\_avg}  & 3.024 & 4.836 & 0.630 & 0.532 & [-6.454, 12.502] & \\
            \text{Post\_avg} & 31.335 & 23.250 & 1.350 & 0.178 & [-14.235, 76.904] & \\
            \text{Pre-Trend Test} & & & & & & 0.0699 \\
            \midrule
            \midrule
            \textbf{Both Yet-to-Be and Never} \\
            \midrule
            \text{y $=$ N° Blood Donations} & & & & & & \\
            \text{(Mean y in Sample = 443.09)} & & & & & & \\
            \\[-0.5em]
            \text{Pre\_avg}  & 3.486 & 3.459 & 1.010 & 0.314 & [-3.294, 10.265] & \\
            \text{Post\_avg} & 32.183 & 20.032 & 1.610 & 0.108 & [-7.078, 71.445] & \\
            \text{Pre-Trend Test} & & & & & & 0.2982 \\
            \bottomrule
        \end{tabular}
        \end{adjustbox}
        \caption{Estimates of ATT of Policy on N° Blood Donations by All Donors, recap for different control groups.}
        \label{tab:alldon_blood}
    \end{table}

    \begin{table}[htbp]
        \centering
        \scriptsize 
        \begin{adjustbox}{width=\textwidth}
        \begin{tabular}{lcccccc}
            \toprule
            Control Group & Coefficient & Std. Err. & z & P$>$\textbar z\textbar & [95\% Conf. Interval] & Test p-value  \\
            \midrule
            \midrule
            \textbf{Yet to Be Treated} \\
            \midrule
            \text{y $=$ N° Plasma Donations} & & & & & & \\
            \text{(Mean y in Sample = 207.33)} & & & & & & \\
            \\[-0.5em]
            \text{Pre\_avg}  & 2.116 & 1.882 & 1.120 & 0.261 & [-1.574, 5.805] & \\
            \text{Post\_avg} & -5.716 & 6.812 & -0.840 & 0.401 & [-19.067, 7.635] & \\
            \text{Pre-Trend Test} & & & & & & 0.4442 \\
            \midrule
            \midrule
            \textbf{Never Treated} \\
            \midrule
            \text{y $=$ N° Plasma Donations} & & & & & & \\
            \text{(Mean y in Sample = 164.53)} & & & & & & \\
            \\[-0.5em]
            \text{Pre\_avg}  & 0.764 & 2.122 & 0.360 & 0.719 & [-3.394, 4.923] & \\
            \text{Post\_avg} & -11.863 & 6.120 & -1.940 & 0.053 & [-23.858, 0.132] & \\
            \text{Pre-Trend Test} & & & & & & 0.2464 \\
            \midrule
            \midrule
            \textbf{Both Yet-to-Be and Never} \\
            \midrule
            \text{y $=$ N°Plasma Donations} & & & & & & \\
            \text{(Mean y in Sample = 165.05)} & & & & & & \\
            \\[-0.5em]
            \text{Pre\_avg}  & 1.547 & 1.814 & 0.850 & 0.394 & [-2.009, 5.102] & \\
            \text{Post\_avg} & -5.403 & 6.942 & -0.780 & 0.436 & [-19.010, 8.203] & \\
            \text{Pre-Trend Test} & & & & & & 0.2898 \\
            \bottomrule
        \end{tabular}
        \end{adjustbox}
        \caption{Estimates of ATT of Policy on N° Plasma Donations by All Donors, recap for different control groups.}
        \label{tab:alldon_plasma}
    \end{table}

    \begin{table}[htbp]
        \centering
        \scriptsize
        \begin{adjustbox}{width=\textwidth}
        \begin{tabular}{lcccccc}
            \toprule
            Gender-Donation Type & Coefficient & Std. Err. & z & P$>$\textbar z\textbar & [95\% Conf. Interval] & Test p-value  \\
            \midrule
            \midrule
            \textbf{Males Blood} \\
            \midrule
            \text{(Mean y in Sample = 391.73)} & & & & & & \\
            \\[-0.5em]
            \text{Pre\_avg}  & 5.726 & 3.467 & 1.650 & 0.099 & [-1.068, 12.521] &  \\
            \text{Post\_avg} & 23.115 & 11.675 & 1.980 & 0.048 & [0.232, 45.998] &  \\
            \text{Pre-Trend Test} & & & & & & 0.2798 \\
            \midrule
            \midrule
            \textbf{Males Plasma} \\
            \midrule
            \text{(Mean y in Sample = 118.10)} & & & & & & \\
            \\[-0.5em]
            \text{Pre\_avg}  & 1.097 & 1.283 & 0.850 & 0.393 & [-1.418, 3.612] &  \\
            \text{Post\_avg} & -3.986 & 4.170 & -0.960 & 0.339 & [-12.159, 4.186] &  \\
            \text{Pre-Trend Test} & & & & & & 0.2642 \\
            \midrule
            \midrule
            \textbf{Females Blood} \\
            \midrule
            \text{(Mean y in Sample = 131.11)} & & & & & & \\
            \\[-0.5em]
            \text{Pre\_avg}  & 1.396 & 1.867 & 0.750 & 0.455 & [-2.264, 5.056] &  \\
            \text{Post\_avg} & 18.647 & 5.818 & 3.200 & 0.001 & [7.244, 30.050] &  \\
            \text{Pre-Trend Test} & & & & & & 0.0749 \\
            \midrule
            \midrule
            \textbf{Females Plasma} \\
            \midrule
            \text{(Mean y in Sample = 89.23)} & & & & & & \\
            \\[-0.5em]
            \text{Pre\_avg}  & 1.019 & 1.112 & 0.920 & 0.360 & [-1.162, 3.199] &  \\
            \text{Post\_avg} & -1.730 & 3.594 & -0.480 & 0.630 & [-8.773, 5.313] &  \\
            \text{Pre-Trend Test} & & & & & & 0.7185 \\
            \bottomrule
        \end{tabular}
        \end{adjustbox}
        \caption{Estimates of ATT of Policy on N° Blood and Plasma Donations, by Male and Female Donors. Control Group: Yet to be Treated.}
        \label{tab:genderhet_blopla}
    \end{table}

    \begin{table}[htbp]
        \centering
        \scriptsize
        \begin{adjustbox}{width=\textwidth}
        \begin{tabular}{lcccccc}
            \toprule
            Gender-Donation Type & Coefficient & Std. Err. & z & P$>$\textbar z\textbar & [95\% Conf. Interval] & Test p-value  \\
            \midrule
            \midrule
            \textbf{All Under-35 Blood} \\
            \midrule
            \text{(Mean y in Sample = 139.96)} & & & & & & \\
            \\[-0.5em]
            \text{Pre\_avg}  & 1.860 & 2.052 & 0.910 & 0.365 & [-2.161, 5.882] &  \\
            \text{Post\_avg} & 14.152 & 6.575 & 2.150 & 0.031 & [1.266, 27.039] &  \\
            \text{Pre-Trend Test} & & & & & & 0.8034 \\
            \midrule
            \midrule
            \textbf{All Under-35 Plasma} \\
            \midrule
            \text{(Mean y in Sample = 42.77)} & & & & & & \\
            \\[-0.5em]
            \text{Pre\_avg}  & 0.456 & 0.703 & 0.650 & 0.517 & [-0.922, 1.833] &  \\
            \text{Post\_avg} & -2.118 & 1.994 & -1.060 & 0.288 & [-6.027, 1.790] &  \\
            \text{Pre-Trend Test} & & & & & & 0.5363 \\
            \midrule
            \midrule
            \textbf{All Over-35 Blood} \\
            \midrule
            \text{(Mean y in Sample = 382.88)} & & & & & & \\
            \\[-0.5em]
            \text{Pre\_avg}  & 5.262 & 3.397 & 1.550 & 0.121 & [-1.396, 11.920] &  \\
            \text{Post\_avg} & 27.609 & 11.291 & 2.450 & 0.014 & [5.480, 49.739] &  \\
            \text{Pre-Trend Test} & & & & & & 0.0756 \\
            \midrule
            \midrule
            \textbf{All Over-35 Plasma} \\
            \midrule
            \text{(Mean y in Sample = 164.56)} & & & & & & \\
            \\[-0.5em]
            \text{Pre\_avg}  & 1.660 & 1.404 & 1.180 & 0.237 & [-1.092, 4.412] &  \\
            \text{Post\_avg} & -3.598 & 5.343 & -0.670 & 0.501 & [-14.071, 6.875] &  \\
            \text{Pre-Trend Test} & & & & & & 0.3958 \\
            \bottomrule
        \end{tabular}
        \end{adjustbox}
        \caption{Estimates of ATT of Policy on N°of Blood and Plasma Donations, by Young (Under 35) Donors and Older (Over 35) Donors. Control Group: Yet to be Treated.}
        \label{tab:agehet_blopla}
    \end{table}

    \begin{table}[htbp]
        \centering
        \scriptsize
        \begin{adjustbox}{width=\textwidth}
        \begin{tabular}{lcccccc}
            \toprule
            Gender-Donation Type & Coefficient & Std. Err. & z & P>\textbar z\textbar & [95\% Conf. Interval] & Test p-value  \\
            \midrule
            \midrule
            \textbf{Males Under-35 Blood} \\
            \midrule
            \text{(Mean y in Sample = 94.62)} & & & & & & \\
            \\[-0.5em]
            \text{Pre\_avg}  & 1.073 & 1.382 & 0.780 & 0.437 & [-1.635, 3.782] &  \\
            \text{Post\_avg} & 7.831 & 4.371 & 1.790 & 0.073 & [-0.736, 16.399] &  \\
            \text{Pre-Trend Test} & & & & & & 0.6620 \\
            \midrule
            \midrule
            \textbf{Females Under-35 Blood} \\
            \midrule
            \text{(Mean y in Sample = 45.34)} & & & & & & \\
            \\[-0.5em]
            \text{Pre\_avg}  & 0.787 & 0.781 & 1.010 & 0.314 & [-0.744, 2.318] &  \\
            \text{Post\_avg} & 6.321 & 2.751 & 2.300 & 0.022 & [0.929, 11.713] &  \\
            \text{Pre-Trend Test} & & & & & & 0.1185 \\
            \midrule
            \midrule
            \textbf{Males Over-35 Blood} \\
            \midrule
            \text{(Mean y in Sample = 297.11)} & & & & & & \\
            \\[-0.5em]
            \text{Pre\_avg}  & 4.653 & 2.274 & 2.050 & 0.041 & [0.196, 9.110] &  \\
            \text{Post\_avg} & 15.284 & 8.133 & 1.880 & 0.060 & [-0.656, 31.224] &  \\
            \text{Pre-Trend Test} & & & & & & 0.0720 \\
            \midrule
            \midrule
            \textbf{Females Over-35 Blood} \\
            \midrule
            \text{(Mean y in Sample = 85.77)} & & & & & & \\
            \\[-0.5em]
            \text{Pre\_avg}  & 0.609 & 1.349 & 0.450 & 0.652 & [-2.035, 3.252] &  \\
            \text{Post\_avg} & 12.326 & 3.778 & 3.260 & 0.001 & [4.920, 19.731] &  \\
            \text{Pre-Trend Test} & & & & & & 0.0246 \\
            \bottomrule
        \end{tabular}
        \end{adjustbox}
        \caption{Estimates of ATT of Policy on N° Blood Donations, by subgroups of Younger (Under 35) and Older (Over 35) Donors. Control Group: Yet to be Treated.}
        \label{tab:gender_age_blood}
    \end{table}

\subsection{Digital Services Impact on First-Time Donors Retention}\label{sec:resRet}

\subsubsection{Probability of Returning after the First Donation}

\begin{table}[htbp]
\centering
\caption{Effect of the Thank-You-Message Service on the Probability of Returning for a Second Donation}
\label{tab:thanks_retention}
\begin{adjustbox}{width=\textwidth}
\begin{tabular}{lcc}
\toprule
 & (1) & (2) \\
 & Within 1 Year & Within 2 Years \\
\midrule

\multicolumn{3}{l}{\textit{Panel A: Overall Treatment Effect}} \\
\addlinespace

Thank-You-Message
    & 0.0316** & 0.0185 \\
    & (0.0137) & (0.0132) \\

\midrule
\multicolumn{3}{l}{\textit{Panel B: Treatment-Effect Heterogeneity}} \\
\addlinespace

Thank-You-Message $\times$ Female
    & 0.0005 & -0.0006 \\
    & (0.0147) & (0.0106) \\

Thank-You-Message $\times$ Age
    & 0.0005 & 0.0008* \\
    & (0.0004) & (0.0004) \\

Thank-You-Message $\times$ Branch Size (log)
    & -0.0398*** & -0.0346*** \\
    & (0.0081) & (0.0084) \\

\midrule
Donor Controls & Yes & Yes \\
First-Donation-Year Fixed Effects & Yes & Yes \\
Local Branch Fixed Effects & Yes & Yes \\
Observations & 35,662 & 35,662 \\
\bottomrule
\end{tabular}
\end{adjustbox}

\vspace{0.2cm}

\begin{minipage}{0.95\textwidth}
\footnotesize
\textit{Notes:} The dependent variable is a binary indicator equal to one if a first-time donor makes a second donation within one year (Column 1) or two years (Column 2) of the initial donation, and zero otherwise. The sample includes donors whose first donation occurred between 2012 and 2018, ensuring a common two-year potential follow-up period. Panel A reports the treatment effect estimated using the parsimonious linear probability model, while Panel B reports the interaction coefficients from the heterogeneous-effects specification. Both specifications include donor age and gender, first-donation-year fixed effects, and local branch fixed effects. Standard errors, reported in parentheses, are clustered at the local AVIS branch level. As an additional check, we also estimated the effect of the Thank-You-Message Service on the probability of making a second donation specifically between one and two years after the first donation. The estimated coefficient is negative (-0.0131) but not statistically significant ($p=0.224$), providing no statistically significant evidence of a differential treatment effect over this interval.

$^{*}p<0.10$, $^{**}p<0.05$, $^{***}p<0.01$.
\end{minipage}

\end{table}

We first examine whether the Thank-You-Message Service affects the probability that first-time donors return for a second donation. To investigate whether the effectiveness of the intervention varies with the time horizon considered, we estimate the probability of returning within one and two years after the initial donation. The results are presented in Table~\ref{tab:thanks_retention}.

The estimates provide some evidence that the Thank-You-Message Service is associated with first-time donors returning, particularly over a shorter time horizon. As shown in Panel A, exposure to the service is associated with a 3.2 percentage point increase in the probability of making a second donation within one year, with the estimated effect statistically significant at the 5\% level. However, when extending the observation window to two years, the estimated effect is approximately 1.8 percentage points and is no longer statistically significant. These findings suggest that the intervention may be more effective in encouraging an earlier return rather than generating a persistent increase in the proportion of donors who eventually return. Nevertheless, this interpretation should be treated with caution, as an additional analysis of the probability of returning specifically between the first and second year does not reveal a statistically significant difference between the effects estimated over the two time horizons.

Turning to the heterogeneity analysis, we find no evidence that the effectiveness of the Thank-You Message differs systematically between male and female donors. The interaction between treatment and gender is small and statistically insignificant in both specifications, suggesting that the intervention generates a broadly similar response across the two groups. Age appears to play a more limited role. Although the interaction between treatment and age is positive in both specifications, it is only marginally significant when considering returns within two years. In this case, the estimated coefficient suggests that each additional year of age is associated with an increase of approximately 0.08 percentage points in the treatment effect on the probability of returning. The marginal effects reported in Table~\ref{tab:thanks_retention_marginal_effects} in the Appendix are consistent with this pattern, with the estimated treatment effect increasing from approximately 1.4 percentage points for donors aged 20 to 4.5 percentage points for those aged 60. However, since the interaction with age is not statistically significant for returns within one year, the evidence of age-related heterogeneity remains relatively weak.

A more interesting pattern emerges when considering the size of the local AVIS branch. The interaction between treatment and branch size is negative and statistically significant at the 1\% level for both time horizons, indicating that the estimated association decreases as branch size increases. In particular, a doubling of branch size is associated with a reduction in the treatment effect of approximately 2.8 percentage points for returns within one year and 2.4 percentage points for returns within two years. This suggests that the intervention may be particularly effective in smaller local branches, where the relationship between donors and the organization may be more personal and direct. In such settings, receiving a Thank-You Message could reinforce an existing sense of involvement and recognition, potentially encouraging donors to return. Although this mechanism cannot be directly tested with the available data, the consistency of the estimated interaction across both time horizons suggests that the organizational context plays an important role in shaping the response to the intervention.

All these results point out that the Thank-You-Message Service is associated with a higher probability of returning within one year, while the evidence of an effect over a two-year horizon is less conclusive. The heterogeneity analysis points to the size of the local branch as the most consistent factor influencing the effectiveness of the intervention, whereas differences by gender and age are either absent or only weakly supported by the estimates.

\subsubsection{Time between First and Second Donation}

\begin{table}[htbp]
\centering
\caption{Effect of Thank-You-Message on Time between First and Second Donation}
\label{tab:thankyou_return_time}
\begin{adjustbox}{width=\textwidth}
\begin{tabular}{lccc}
\toprule
& (1) & (2) & (3) \\
& All Donations & Blood Donations & Plasma Donations \\
\midrule

\multicolumn{4}{l}{\textit{Panel A: Overall Effect}} \\[2pt]

Thank-You-Message
    & -0.0325$^{*}$
    & -0.0419$^{**}$
    & 0.0423 \\
    & (0.0192)
    & (0.0205)
    & (0.0541) \\

\midrule

\multicolumn{4}{l}{\textit{Panel B: Treatment-Effect Heterogeneity}} \\[2pt]

Thank-You-Message $\times$ Female
    & 0.0188
    & 0.0240
    & -0.0669 \\
    & (0.0291)
    & (0.0176)
    & (0.0756) \\

Thank-You-Message $\times$ Age
    & -0.0011$^{*}$
    & -0.0002
    & -0.0037 \\
    & (0.0006)
    & (0.0007)
    & (0.0028) \\

Thank-You-Message $\times$ Branch size
    & 0.0293$^{**}$
    & 0.0182$^{*}$
    & 0.0896$^{**}$ \\
    & (0.0119)
    & (0.0099)
    & (0.0401) \\

\midrule
Donor controls & Yes & Yes & Yes \\
First-donation-year fixed effects & Yes & Yes & Yes \\
Local branch fixed effects & Yes & Yes & Yes \\
Observations & 29,157 & 23,770 & 4,731 \\
\bottomrule
\end{tabular}
\end{adjustbox}

\begin{minipage}{0.94\textwidth}
\footnotesize
\textit{Notes:} The dependent variable is the logarithm of the number of days between the first and second donation. The sample is restricted to first-time donors who made a second donation within two years of their first donation. Column (1) includes second donations of any type, Column (2) includes donors whose second donation was a whole blood donation, and Column (3) includes donors whose second donation was a plasma donation. Panel A reports the coefficient on the Thank-You-Message indicator from the parsimonious specification in Equation~\ref{eq:donor_baseline}. Panel B reports the treatment interaction coefficients from the heterogeneous specification in Equation~\ref{eq:donor_heterogeneity}. All specifications include donor age and gender, first-donation-year fixed effects, and local branch fixed effects. Standard errors, reported in parentheses, are clustered at the local branch level. $^{*}p<0.10$, $^{**}p<0.05$, $^{***}p<0.01$.
\end{minipage}
\end{table}

Here the first step is to evaluate whether receiving a Thank-You Message affects the time between a donor's first and second donation. The results are reported in Table \ref{tab:thankyou_return_time}, and specifically Panel A presents the overall treatment effect from the parsimonious specification, while Panel B reports the interaction terms from the heterogeneity analysis.

The results provide some evidence that the Thank-You Message Service accelerates the return of first-time donors. When all types of second donations are considered together, exposure to the service is associated with a reduction of approximately 3.2\% in the number of days between the first and second donation, although the effect is only statistically significant at the 10\% level.\footnote{Since the dependent variable is expressed in logarithmic form, percentage changes are calculated as $100 \times (e^{\hat{\beta}} - 1)$, where $\hat{\beta}$ is the estimated treatment coefficient. The same transformation is applied to the estimated marginal effects when interpreting treatment-effect heterogeneity.} The pattern is clearer when focusing on whole blood donations, for which exposure to the service is associated with an approximately 4.1\% shorter interval between the first and the second donation, with the estimated coefficient statistically significant at the 5\% level. In contrast, no statistically significant effect emerges for plasma donations, suggesting that the service does not produce a comparable acceleration in return behavior for this type of donation.

Turning to the heterogeneity analysis, we find no statistically significant differences in the treatment effect between male and female donors. Age appears to play a role, although the evidence is relatively weak. In the pooled sample, the interaction between treatment and age is negative and marginally significant, suggesting that the effectiveness of the Thank-You Message in reducing the time to return increases with donor age. This pattern is also reflected in the marginal effects reported in Table~\ref{tab:thankyou_marginal_effects_time} in the Appendix. In particular, the estimated reduction in the time between donations increases from approximately 2.1\% for donors aged 20 to 6.4\% for those aged 60, although the effect becomes statistically significant only from around age 40. However, the interaction with age is not statistically significant when blood and plasma donations are considered separately, suggesting that this dimension of heterogeneity should be interpreted with some caution. The marginal effects by gender, also reported in the Appendix, do not provide evidence of systematic differences between male and female donors.

A clearer dimension of heterogeneity is represented by the size of the local AVIS branch. The positive interaction between treatment and branch size indicates that the effectiveness of the Thank-You Message in reducing the time to return decreases as branch size increases. More specifically, in the pooled sample, a doubling of branch size is associated with an approximately 2 percentage point increase in the treatment effect on log return time, implying a smaller reduction in the number of days between donations. This relationship is statistically significant at the 5\% level and is also observed when blood and plasma donations are considered separately, although the evidence for blood donations is weaker. Overall, these findings suggest that the Thank-You Message may be more effective in accelerating return behavior among donors belonging to smaller local branches.

As an additional robustness check, we estimate Cox proportional hazards models to examine the timing of the second donation while accounting for donors who do not return within the observation period. The results, reported in Appendix~\ref{sec:appcox}, show that exposure to the Thank-You-Message Service is associated with a significantly higher hazard of returning for a second donation over both one-year and two-year follow-up periods. These findings provide complementary evidence consistent with the positive association between the service and a more timely return among first-time donors.

\section{Discussion}
\label{sec:disc}

The results of this study suggest that relatively simple and low-cost digital communication policies can improve blood donation outcomes, although their effectiveness varies across donation types and behavioral dimensions. At the branch level, the services significantly increase whole blood donations, while no comparable effects emerge for plasma. At the individual level, the Thank-You Message Service is associated with a higher probability of returning within one year and a shorter interval between the first and second donation, particularly for whole blood donors. 

The different responses observed for whole blood and plasma donations may reflect differences in the nature of these activities and donor commitment. Whole blood donation generally requires less time, potentially making participation more responsive to simple organizational interventions. Plasma donation, by contrast, involves longer procedures and may attract donors with more established donation routines, whose behavior could be less sensitive to standardized communication. This interpretation is consistent with previous evidence on the role of donation experience and commitment \autocite{fosgaard2020can}, although these mechanisms cannot be directly tested with the available data.

The retention analysis also suggests that follow-up communication may be particularly relevant shortly after the first donation. Receiving a message of appreciation could reinforce the perceived value of the donation experience and encourage an earlier return. However, the effect may also operate through increased attention to the donation organization or greater awareness of future donation opportunities. The available data do not allow us to distinguish between these mechanisms, nor do they provide clear evidence of a persistent increase in the probability of returning over a longer horizon.

Donor characteristics play an important role in shaping responses to digital communication. The branch-level analysis shows stronger effects on donation volumes among women and younger donors, suggesting that these groups may be particularly responsive to interventions encouraging participation. In the retention analysis, the evidence is more subtle: gender differences are not statistically significant, while some age-related heterogeneity emerges, particularly in the timing of the second donation. These differences suggest that the effectiveness of digital communication may vary not only across donor groups, but also according to the specific behavioral outcome considered.

Another dimension of heterogeneity in the retention analysis concerns the size of the local AVIS branch. The Thank-You-Message Service appears less effective in larger branches, both in terms of the probability of returning and the time between donations. One possible explanation is that donors in smaller branches may have closer relationships with staff and a stronger sense of community, making follow-up messages more meaningful. However, the available data do not allow us to directly test this mechanism.

From a policy perspective, digital communication offers a relatively inexpensive and scalable tool for improving donor management. Reminder services may help sustain donation activity, while thank-you messages can encourage first-time donors to return, addressing two important challenges for blood donation organizations. The heterogeneity observed across donor groups also suggests that adapting communication strategies to different donor characteristics and stages of the donation process could further improve their effectiveness.

Some limitations should be acknowledged. First of all, the administrative data do not allow us to verify whether donors actually opened or read the e-mails. Treatment exposure is therefore measured through the adoption of the service at the branch level, without the possibility of verifying individual engagement with the communication. Furthermore, from a methodological perspective, although the staggered Difference-in-Differences approach used for the analysis of donation volumes supports a causal interpretation under its identifying assumptions, unobserved organizational changes occurring around the adoption of digital services could still influence the estimates. This concern is even more relevant for the retention analysis, which accounts for donor characteristics and branch and year fixed effects but does not rely on the same causal identification strategy. Moreover, the analysis of the time between donations is restricted to donors who return, potentially introducing selection bias. Such a concern is partly addressed by the Cox analysis in Appendix~\ref{sec:appcox}, which instead also accounts for non-returning donors through right-censoring.

At the same time, reasoning in terms of external validity, the broader implications of the results may extend beyond the specific regional context of Tuscany, Italy, that is studied here. Indeed, many other European countries also rely on voluntary and non-remunerated donation systems, where organizations face similar challenges in donor recruitment and retention. In these contexts, low-digital communication could represent a scalable and useful tool, although its effectiveness may strongly depend on institutional arrangements and on the characteristics of the donor population.

Maintaining an adequate blood supply requires attention not only to the recruitment of new donors, but also to their willingness to return after an initial donation. The evidence presented in this study indicates that relatively simple digital communication services may help address both dimensions, particularly by supporting whole blood donation volumes and encouraging a more timely second donation among first-time donors. Whether these short-term responses translate into sustained donation habits over subsequent years remains an important question for future research.


\newpage

\appendix

\section{Reminder and Thanks-Message text}\label{sec:appmessexample}
   \renewcommand{\thetable}{A.\arabic{table}}
\setcounter{table}{0}
\renewcommand{\thefigure}{A.\arabic{figure}}
\setcounter{figure}{0}

\begin{figure}[htbp]
    \centering
    \includegraphics[width=0.99\textwidth]{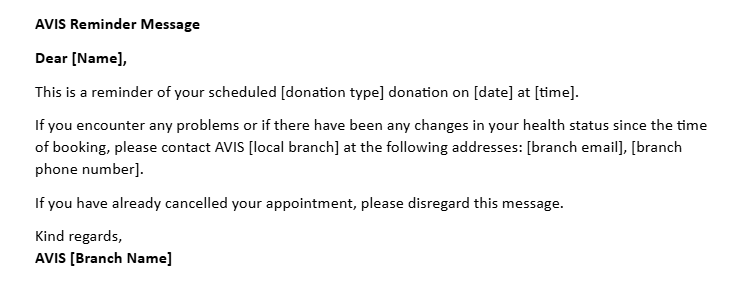}
    \caption{Full text of the AVIS Reminder Message.}
    \label{fig:avis_reminder_message}
\end{figure}

\begin{figure}[htbp]
    \centering
    \includegraphics[width=0.99\textwidth]{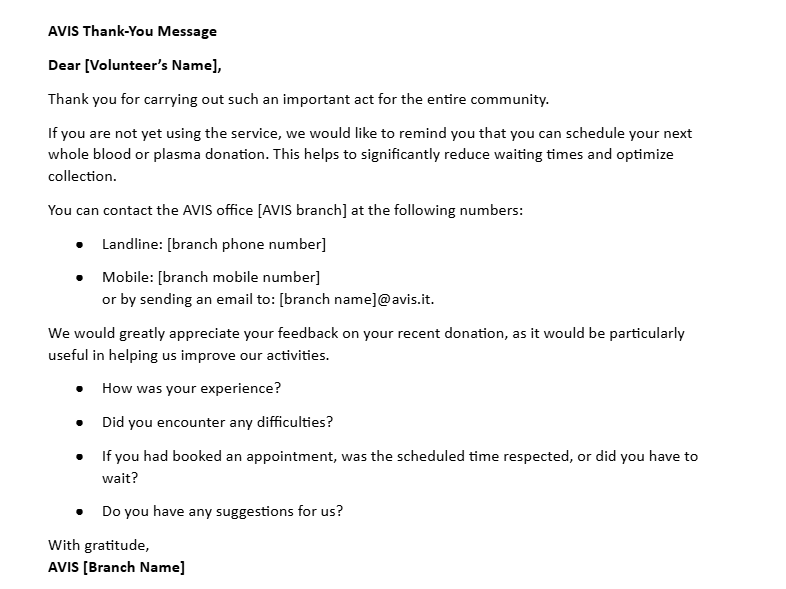}
    \caption{Full text of the AVIS Thank-You Message}
    \label{fig:avis_thank_you_message}
\end{figure}

This Appendix reports the full text, translated into English, of the messages that are sent by e-mail to the donors as Reminder service (Figure \ref{fig:avis_reminder_message}) and Thank-You-Message service (Figure \ref{fig:avis_thank_you_message}).

\newpage

\section{Marginal Effects of the Thank-You-Message Service on First-Time Donor Retention}\label{sec:appmargins}
   \renewcommand{\thetable}{B.\arabic{table}}
\setcounter{table}{0}
\renewcommand{\thefigure}{B.\arabic{figure}}
\setcounter{figure}{0}

This appendix complements the treatment-effect heterogeneity analysis presented in Section~\ref{sec:resRet} by reporting the estimated marginal effects of the Thank-You-Message Service across selected donor characteristics. The analysis considers both the probability of returning for a second donation and the time elapsed between the first and second donation.

Table~\ref{tab:thanks_retention_marginal_effects} presents the estimated treatment effects on the probability of returning within one and two years, separately by gender and at selected donor ages. Table~\ref{tab:thankyou_marginal_effects_time} reports the corresponding marginal effects on the time between donations, considering all second donations together and distinguishing between whole blood and plasma donations.

These estimates provide a more direct interpretation of the treatment effects implied by the heterogeneous specifications. However, the statistical significance of a marginal effect at a particular value of a donor characteristic does not, by itself, establish statistically significant treatment-effect heterogeneity. Differences in treatment effects across groups or ages should therefore be interpreted in conjunction with the corresponding interaction coefficients reported in the main analysis.

\begin{table}[htbp]
\centering
\caption{Marginal Effects of the Thank-You-Message Service on the Probability of Returning for a Second Donation}
\label{tab:thanks_retention_marginal_effects}

\begin{tabular}{lcc}
\toprule
& (1) & (2) \\
& Within 1 Year & Within 2 Years \\
\midrule

\multicolumn{3}{l}{\textit{Panel A: Marginal Effects by Gender}} \\[2pt]

Male
    & 0.0379$^{**}$
    & 0.0248$^{*}$ \\
    & (0.0181)
    & (0.0145) \\

Female
    & 0.0384$^{*}$
    & 0.0242 \\
    & (0.0203)
    & (0.0184) \\

\midrule

\multicolumn{3}{l}{\textit{Panel B: Marginal Effects at Selected Ages}} \\[2pt]

Age 20
    & 0.0319$^{*}$
    & 0.0136 \\
    & (0.0179)
    & (0.0176) \\

Age 30
    & 0.0364$^{**}$
    & 0.0215 \\
    & (0.0176)
    & (0.0159) \\

Age 40
    & 0.0409$^{**}$
    & 0.0294$^{*}$ \\
    & (0.0181)
    & (0.0152) \\

Age 50
    & 0.0455$^{**}$
    & 0.0372$^{**}$ \\
    & (0.0194)
    & (0.0157) \\

Age 60
    & 0.0500$^{**}$
    & 0.0451$^{**}$ \\
    & (0.0213)
    & (0.0172) \\

\midrule
Observations & 35,661 & 35,661 \\
\bottomrule
\end{tabular}

\vspace{0.2cm}

\begin{minipage}{0.94\textwidth}
\footnotesize
\textit{Notes:} The table reports marginal effects of the Thank-You-Message Service estimated from the heterogeneous specification in Equation~\ref{eq:donor_heterogeneity}. The dependent variable is a binary indicator equal to one if a first-time donor makes a second donation within one year (Column 1) or two years (Column 2) of the initial donation, and zero otherwise. The sample includes donors whose first donation occurred between 2012 and 2018, allowing for a common two-year potential follow-up period. Panel A reports average marginal effects separately by donor gender. Panel B reports average marginal effects evaluated at selected donor ages, averaging over the remaining observed characteristics. All specifications include donor age and gender, their interactions with treatment, the interaction between treatment and the logarithm of local branch size, first-donation-year fixed effects, and local branch fixed effects. Standard errors, reported in parentheses, are clustered at the local AVIS branch level. Coefficients represent changes in probability and can be multiplied by 100 to obtain percentage-point effects. $^{}p<0.10$, $^{}p<0.05$, $^{**}p<0.01$.
\end{minipage}
\end{table}

\begin{table}[htbp]
\centering
\caption{Marginal Effects of the Thank-You-Message Service on Time to Second Donation}
\label{tab:thankyou_marginal_effects_time}

\begin{adjustbox}{width=\textwidth}
\begin{tabular}{lccc}
\toprule
& (1) & (2) & (3) \\
& All Donations & Blood Donations & Plasma Donations \\
\midrule

\multicolumn{4}{l}{\textit{Panel A: Marginal Effects by Gender}} \\[2pt]

Male
    & -0.0455$^{*}$
    & -0.0548$^{**}$
    & 0.0802 \\
    & (0.0253)
    & (0.0245)
    & (0.0761) \\

Female
    & -0.0267
    & -0.0308
    & 0.0132 \\
    & (0.0253)
    & (0.0223)
    & (0.0453) \\

\midrule

\multicolumn{4}{l}{\textit{Panel B: Marginal Effects at Selected Ages}} \\[2pt]

Age 20
    & -0.0208
    & -0.0424
    & 0.0907 \\
    & (0.0210)
    & (0.0273)
    & (0.0644) \\

Age 30
    & -0.0321
    & -0.0444$^{*}$
    & 0.0536 \\
    & (0.0205)
    & (0.0233)
    & (0.0485) \\

Age 40
    & -0.0435$^{**}$
    & -0.0464$^{**}$
    & 0.0164 \\
    & (0.0217)
    & (0.0212)
    & (0.0462) \\

Age 50
    & -0.0548$^{**}$
    & -0.0484$^{**}$
    & -0.0207 \\
    & (0.0246)
    & (0.0216)
    & (0.0591) \\

Age 60
    & -0.0661$^{**}$
    & -0.0503$^{**}$
    & -0.0579 \\
    & (0.0286)
    & (0.0244)
    & (0.0803) \\

\midrule
Observations & 29,157 & 23,770 & 4,731 \\
\bottomrule
\end{tabular}
\end{adjustbox}

\vspace{0.2cm}

\begin{minipage}{0.94\textwidth}
\footnotesize
\textit{Notes:} The table reports marginal effects of the Thank-You-Message Service obtained from the heterogeneous specification in Equation~\ref{eq:donor_heterogeneity}. The dependent variable is the logarithm of the number of days between the first and second donation. The sample is restricted to first-time donors who made a second donation within two years of their first donation. Column (1) includes second donations of any type, Column (2) includes donors whose second donation was a whole blood donation, and Column (3) includes donors whose second donation was a plasma donation. Panel A reports average marginal effects separately by donor gender. Panel B reports average marginal effects evaluated at selected donor ages, averaging over the remaining observed characteristics. All specifications include donor age and gender, their interactions with treatment, the interaction between treatment and the logarithm of local branch size, first-donation-year fixed effects, and local branch fixed effects. Standard errors, reported in parentheses, are clustered at the local AVIS branch level. Since the dependent variable is expressed in logarithmic form, marginal effects can be converted into percentage changes using $100\times(e^{\hat{\beta}}-1)$. $^{}p<0.10$, $^{}p<0.05$, $^{**}p<0.01$.
\end{minipage}
\end{table}


\newpage 

\section{Cox Proportional Hazards Analysis of First-Time Donor Retention}\label{sec:appcox}
   \renewcommand{\thetable}{C.\arabic{table}}
\setcounter{table}{0}
\renewcommand{\thefigure}{C.\arabic{figure}}
\setcounter{figure}{0}

As an additional robustness check, we examine the relationship between the Thank-You-Message Service and first-time donor retention using a Cox proportional hazards model. This approach complements the analyses presented in Section~\ref{sec:resRet} by accounting for the timing of the second donation while also including donors who do not return within the observation period. In contrast to the analysis of the time between donations, which is necessarily restricted to donors who make a second donation, the survival analysis incorporates both returning and non-returning donors through right-censoring.

The analysis focuses on first-time donors whose initial donation occurred between 2012 and 2018, ensuring a common potential follow-up period. We estimate two specifications, considering the occurrence of a second donation within one year and within two years of the initial donation, respectively. For donors who return within the relevant period, survival time is measured as the number of days between the first and second donation. Donors who do not return within the observation window are right-censored at 365 days in the one-year specification and at 730 days in the two-year specification. Both models control for donor age, gender, and the year of the first donation. The Cox regressions are stratified by local AVIS branch, allowing the baseline hazard to differ across branches, and standard errors are clustered at the branch level.

\begin{table}[htbp]
\centering
\caption{Cox Proportional Hazards Estimates of the Thank-You-Message Service}
\label{tab:thankyou_cox}

\begin{adjustbox}{width=\textwidth}
\begin{tabular}{lcc}
\toprule
& (1) & (2) \\
& Within 1 Year & Within 2 Years \\
\midrule

Thank-You-Message (Hazard Ratio)
    & 1.097$^{***}$
    & 1.083$^{**}$ \\
    & (0.0378)
    & (0.0352) \\

\midrule

Donor Controls (Age, Gender)
    & Yes & Yes \\

First-Donation-Year Controls
    & Yes & Yes \\

Stratification by Local Branch
    & Yes & Yes \\

Clustered Standard Errors (Branch)
    & Yes & Yes \\

\midrule

Observations
    & 35,662 & 35,662 \\

Second-Donation Events
    & 24,543 & 29,157 \\

\bottomrule
\end{tabular}
\end{adjustbox}

\vspace{0.2cm}

\begin{minipage}{0.94\textwidth}
\footnotesize
\textit{Notes:} The table reports hazard ratios from Cox proportional hazards regressions examining the association between the Thank-You-Message Service and the timing of the second donation. The event of interest is the first observed return for a second donation. Column (1) considers a one-year follow-up period, with donors who do not return within 365 days treated as right-censored. Column (2) extends the follow-up period to two years, with right-censoring at 730 days. The sample includes first-time donors whose initial donation occurred between 2012 and 2018. Both specifications control for donor age, gender, and first-donation-year indicators, and are stratified by local AVIS branch. Standard errors, reported in parentheses, are clustered at the local branch level. Hazard ratios greater than one indicate a higher instantaneous rate of returning for a second donation. $^{*}p<0.10$, $^{**}p<0.05$, $^{***}p<0.01$.
\end{minipage}
\end{table}

The results, reported in Table~\ref{tab:thankyou_cox}, are consistent with the evidence presented in the main analysis. In the one-year specification, exposure to the Thank-You-Message Service is associated with a 9.7\% higher hazard of making a second donation, with the estimated association statistically significant at the 1\% level. When extending the observation window to two years, the estimated hazard ratio remains positive and statistically significant, corresponding to an approximately 8.3\% higher hazard of returning. Although the estimated hazard ratio is slightly smaller over the longer observation period, this difference should not be interpreted as evidence of a statistically significant decline in the treatment effect over time.

These findings provide complementary evidence that the Thank-You-Message Service is associated with a more timely return among first-time donors. The strength of the Cox analysis consists in incorporating those donors who do not make a second donation within the observation window, thus extending the assessment beyond the subsample of returning donors considered in the regressions on the time between donations. The results are therefore consistent with the main findings on donor retention.


\clearpage
\printbibliography

@article{ou2020effective,
  title={Effective methods for reactivating inactive blood donors: a stratified randomised controlled study},
  author={Ou-Yang, Jian and Bei, Chun-Hua and Liang, Hua-Qin and He, Bo and Chen, Jin-Yan and Fu, Yong-Shui},
  journal={BMC Public Health},
  volume={20},
  pages={1--11},
  year={2020},
  publisher={Springer}
}

@article{torrent2021using,
  title={Using digital platforms to promote blood donation: motivational and preliminary evidence from Latin America and Spain},
  author={Torrent-Sellens, Joan and Salazar-Concha, Cristian and Ficapal-Cus{\'\i}, Pilar and Saig{\'\i}-Rubi{\'o}, Francesc},
  journal={International journal of environmental research and public health},
  volume={18},
  number={8},
  pages={4270},
  year={2021},
  publisher={MDPI}
}

@article{appiah2018determinants,
  title={Determinants of intention to use mobile phone caller tunes to promote voluntary blood donation: cross-sectional study},
  author={Appiah, Bernard and Burdine, James N and Aftab, Ammar and Asamoah-Akuoko, Lucy and Anum, David A and Kretchy, Irene A and Samman, Elfreda W and Appiah, Patience B and Bates, Imelda and others},
  journal={JMIR mHealth and uHealth},
  volume={6},
  number={5},
  pages={e9752},
  year={2018},
  publisher={JMIR Publications Inc., Toronto, Canada}
}

@article{graf2023blood,
  title={Blood donor incentives across 63 countries: the BEST collaborative study},
  author={Graf, Caroline and Oteng-Attakora, Krystal and Ferguson, Eamonn and Vassallo, Ralph and Merz, Eva-Maria and Biomedical Excellence for Safer Transfusion Collaborative and others},
  journal={Transfusion medicine reviews},
  pages={150809},
  year={2023},
  publisher={Elsevier}
}

@inproceedings{mcelfresh2020matching,
  title={Matching algorithms for blood donation},
  author={McElfresh, Duncan C and Kroer, Christian and Pupyrev, Sergey and Sodomka, Eric and Sankararaman, Karthik Abinav and Chauvin, Zack and Dexter, Neil and Dickerson, John P},
  booktitle={Proceedings of the 21st ACM Conference on Economics and Computation},
  pages={463--464},
  year={2020}
}

@article{sun2019mobile,
  title={Mobile messaging for offline group formation in prosocial activities: A large field experiment},
  author={Sun, Tianshu and Gao, Guodong and Jin, Ginger Zhe},
  journal={Management Science},
  volume={65},
  number={6},
  pages={2717--2736},
  year={2019},
  publisher={INFORMS}
}

@article{callaway2021difference,
  title={Difference-in-differences with multiple time periods},
  author={Callaway, Brantly and Sant’Anna, Pedro HC},
  journal={Journal of econometrics},
  volume={225},
  number={2},
  pages={200--230},
  year={2021},
  publisher={Elsevier}
}

@article{bilancini2021symbolic,
  title={Symbolic incentives can affect the frequency of blood and plasma donations: Evidence from 12 years of donors’ behavior and donation awards},
  author={Bilancini, Ennio and Boncinelli, Leonardo and Di Paolo, Roberto and Menicagli, Dario and Ricciardi, Emiliano and Serti, Francesco},
  year={2021},
  publisher={PsyArXiv}
}

@article{bilancini2022prosocial,
  title={Prosocial behavior in emergencies: Evidence from blood donors recruitment and retention during the COVID-19 pandemic},
  author={Bilancini, Ennio and Boncinelli, Leonardo and Di Paolo, Roberto and Menicagli, Dario and Pizziol, Veronica and Ricciardi, Emiliano and Serti, Francesco},
  journal={Social science \& medicine},
  volume={314},
  pages={115438},
  year={2022},
  publisher={Elsevier}
}

@article{guiddi2015new,
  title={New donors, loyal donors, and regular donors: Which motivations sustain blood donation?},
  author={Guiddi, Paolo and Alfieri, Sara and Marta, Elena and Saturni, Vincenzo},
  journal={Transfusion and apheresis science},
  volume={52},
  number={3},
  pages={339--344},
  year={2015},
  publisher={Elsevier}
}

@article{saturni2017vis,
  title={La VIS di AVIS. La valutazione di impatto economico e sociale dell'Associazione Volontari Italiani del Sangue},
  author={Saturni, Vincenzo and Fiorentini, Giorgio and Ricciuti, Elisa and others},
  year={2017},
  publisher={Franco Angeli}
}

@article{bani2011motivation,
  title={Motivation in Italian whole blood donors and the role of commitment},
  author={Bani, Marco and Strepparava, Maria Grazia},
  journal={Psychology, health \& medicine},
  volume={16},
  number={6},
  pages={641--649},
  year={2011},
  publisher={Taylor \& Francis}
}

@article{greinacher2010demographic,
  title={Demographic changes: the impact for safe blood supply},
  author={Greinacher, Andreas and Fendrich, Konstanze and Hoffmann, Wolfgang},
  journal={Transfusion Medicine and Hemotherapy},
  volume={37},
  number={3},
  pages={141--148},
  year={2010},
  publisher={S. Karger AG Basel, Switzerland}
}

@article{seifried2011much,
  title={How much blood is needed?},
  author={Seifried, Erhard and Kl{\"u}ter, Harald and Weidmann, Christian and Staudenmaier, T and Schrezenmeier, Hubert and Henschler, Reinhard and Greinacher, A and Mueller, Markus M},
  journal={Vox sanguinis},
  volume={100},
  number={1},
  pages={10--21},
  year={2011},
  publisher={Wiley Online Library}
}

@article{carter2011donor,
  title={Donor recruitment in the 21st century: challenges and lessons learned in the first decade},
  author={Carter, Moira C and Wilson, Jennifer and Redpath, Gordon S and Hayes, Paul and Mitchell, Carol},
  journal={Transfusion and apheresis science},
  volume={45},
  number={1},
  pages={31--43},
  year={2011},
  publisher={Elsevier}
}

@article{niklas2023impact,
  title={The impact of digital transformation on blood donation and donor characteristics},
  author={Niklas, Norbert and Loimayr, Claudia and Lenz, Julia and S{\"u}{\ss}ner, Susanne and Schuster, Gerhard and Jungwirth, David and Watzinger, Werner and Federsel, Stephan},
  journal={Transfusion Medicine and Hemotherapy},
  volume={50},
  number={6},
  pages={531--538},
  year={2023},
  publisher={S. Karger AG}
}

@article{van2015easy,
  title={Easy come, easy go. Retention of blood donors},
  author={Van Dongen,  Anne},
  journal={Transfusion Medicine},
  volume={25},
  number={4},
  pages={227--233},
  year={2015},
  publisher={Wiley Online Library}
}

@article{fosgaard2020can,
  title={Can text messages save lives? A field experiment on blood donor motivation},
  author={Fosgaard, Toke and Hansen, Lars and Jacobsen, Catrine and S{\o}rensen, Erik and Romose, Merle and Ullum, Henrik},
  journal={Transfusion},
  volume={60},
  number={3},
  pages={460--465},
  year={2020},
  publisher={Wiley Online Library}
}

@article{bednall2013systematic,
  title={A systematic review and meta-analysis of antecedents of blood donation behavior and intentions},
  author={Bednall, Timothy C and Bove, Liliana L and Cheetham, Ali and Murray, Andrea L},
  journal={Social science \& medicine},
  volume={96},
  pages={86--94},
  year={2013},
  publisher={Elsevier}
}

@article{schreiber2006convenience,
  title={Convenience, the bane of our existence, and other barriers to donating},
  author={Schreiber, George B and Schlumpf, Karen S and Glynn, Simone A and Wright, David J and Tu, Yongling and King, Melissa R and Higgins, Martha J and Kessler, Debra and Gilcher, Ronald and Nass, Catharie C and others},
  journal={Transfusion},
  volume={46},
  number={4},
  pages={545--553},
  year={2006},
  publisher={Wiley Online Library}
}

@article{lacetera2012will,
  title={Will there be blood? Incentives and displacement effects in pro-social behavior},
  author={Lacetera, Nicola and Macis, Mario and Slonim, Robert},
  journal={American Economic Journal: Economic Policy},
  volume={4},
  number={1},
  pages={186--223},
  year={2012},
  publisher={American Economic Association}
}

@article{wildman2009blood,
  title={Blood donation and the nature of altruism},
  author={Wildman, John and Hollingsworth, Bruce},
  journal={Journal of health economics},
  volume={28},
  number={2},
  pages={492--503},
  year={2009},
  publisher={Elsevier}
}

@article{sun2016solving,
  title={Solving shortage in a priceless market: Insights from blood donation},
  author={Sun, Tianshu and Lu, Susan Feng and Jin, Ginger Zhe},
  journal={Journal of health economics},
  volume={48},
  pages={149--165},
  year={2016},
  publisher={Elsevier}
}

@article{leipnitz2018providing,
  title={Providing health checks as incentives to retain blood donors—evidence from two field experiments},
  author={Leipnitz, Sigrun and de Vries, Martha and Clement, Michel and Mazar, Nina},
  journal={International Journal of Research in Marketing},
  volume={35},
  number={4},
  pages={628--640},
  year={2018},
  publisher={Elsevier}
}

@article{titmuss1970gift,
  title={The gift relationship. From human blood to social policy.},
  author={Titmuss, RM},
  year={1970}
}

@article{lacetera2010all,
  title={Do all material incentives for pro-social activities backfire? The response to cash and non-cash incentives for blood donations},
  author={Lacetera, Nicola and Macis, Mario},
  journal={Journal of Economic Psychology},
  volume={31},
  number={4},
  pages={738--748},
  year={2010},
  publisher={Elsevier}
}

@article{lacetera2013economic,
  title={Economic rewards to motivate blood donations},
  author={Lacetera, Nicola and Macis, Mario and Slonim, Robert},
  journal={Science},
  volume={340},
  number={6135},
  pages={927--928},
  year={2013},
  publisher={American Association for the Advancement of Science}
}

\end{document}